\documentclass[preprint,12pt,numbers,sort&compress]{elsarticle}

\usepackage[T1]{fontenc}
\usepackage[utf8]{inputenc}
\usepackage{amsmath,amssymb,amsfonts}
\usepackage{graphicx}
\graphicspath{{./image/}}
\usepackage{float}
\usepackage{textcomp}
\usepackage{xcolor}
\usepackage{array}
\usepackage{booktabs}
\usepackage{multirow}
\usepackage{adjustbox}
\usepackage{enumitem}
\usepackage[expansion=false]{microtype}
\usepackage{url}
\usepackage[hidelinks]{hyperref}
\usepackage{lineno}
\modulolinenumbers[5]

\journal{Computers \& Security}

\begin{document}

\begin{frontmatter}

\title{Bounding the Illusion: A Formal and Empirical Account of Precision Inflation, Reproducibility, and Robustness in Provenance-Based Intrusion Detection}

\author[esi]{Oussama Benreskallah\corref{cor1}}
\ead{o\_benreskallah@esi.dz}
\author[liris]{Hamida Seba}
\ead{hamida.seba@liris.cnrs.fr}
\author[esi]{Walid-Khaled Hidouci}
\ead{w\_hidouci@esi.dz}
\author[esi]{Karima Amrouche}
\ead{k\_amrouche@esi.dz}

\cortext[cor1]{Corresponding author.}

\affiliation[esi]{organization={Laboratoire de la Communication dans les Syst\`emes Informatiques (LCSI), \'Ecole Nationale Sup\'erieure d'Informatique (ESI, ex-INI)},
            addressline={Oued Smar},
            city={Alger},
            postcode={16058},
            country={Alg\'erie}}

\affiliation[liris]{organization={Laboratoire d'InfoRmatique en Image et Syst\`emes d'information (LIRIS), UMR5205 CNRS/INSA Lyon/Universit\'e Claude Bernard Lyon 1/Universit\'e Lumi\`ere Lyon 2/\'Ecole Centrale de Lyon, \'Equipe GOAL},
            city={Villeurbanne},
            country={France}}

\begin{abstract}
Provenance-based intrusion detection systems often report precision above 0.90 on DARPA benchmarks. Many detectors identify attacks only after they have propagated through the system, so their alerts may point to nearby nodes rather than the attack node itself. Several studies therefore consider a detection correct if it falls within two hops of a ground-truth attack node. This paper investigates the impact of this evaluation convention on reported detection performance.

We derive a distribution-free bound on precision inflation under two-hop matching: the inflation factor is always at least one, and is bounded above by the mean size of the two-hop neighborhood around a ground-truth attack node, divided by the detector's recall, with no assumption needed about how attack nodes are distributed in the graph. We also evaluate four intrusion detectors under both two-hop matching and strict node-level matching to quantify the difference between the two protocols in practice.

We further examine the consistency and reproducibility of existing evaluation practices. We identify five labeling conventions that prevent direct comparisons across studies, and conduct an independent reproducibility audit of eight recent systems; none could be fully reproduced, and the obstacles fall into four categories. Finally, we assess detector robustness against attacks that preserve the intrusion itself while modifying its surrounding context. All tested detectors are vulnerable.

These results highlight three limitations in provenance-based intrusion detection evaluation: metric inflation, limited reproducibility, and insufficient robustness. We introduce RIGOR, a checklist that makes these limitations explicit and supports more reliable comparisons across systems.
\end{abstract}


\end{frontmatter}

\begin{highlights}
\item Proposition 2 proves 2-hop TP labeling inflates PIDS precision, bounded by mean two-hop ball size.
\item First-party reruns: 4 detectors, 5 graphs, inflation measured at $2\times$--$8{,}409\times$.
\item Five PIDS evaluation protocols (P1--P5) formalized, shown mutually incomparable.
\item Independent audit: zero of eight premier-venue provenance IDS are fully reproducible.
\item All five systems evaded 100\% by mimicry attacks; RIGOR (4 requirements) is proposed.
\end{highlights}

\section{Introduction}\label{sec:intro}

A provenance-based intrusion detection system (PIDS) represents host activity as a graph of operating-system events. It flags anything that departs from normal behavior. These systems are reactive by nature. They detect an attack only after it has already spread through the graph. By the time a detector responds, the compromised node is surrounded almost entirely by benign neighbors (Section~\ref{sec:heterophily}, Proposition~1). The alert therefore rarely points to that node directly. It usually points somewhere in the surrounding neighborhood instead.

\begin{figure}[H]
\centering
  \includegraphics[width=0.92\textwidth]{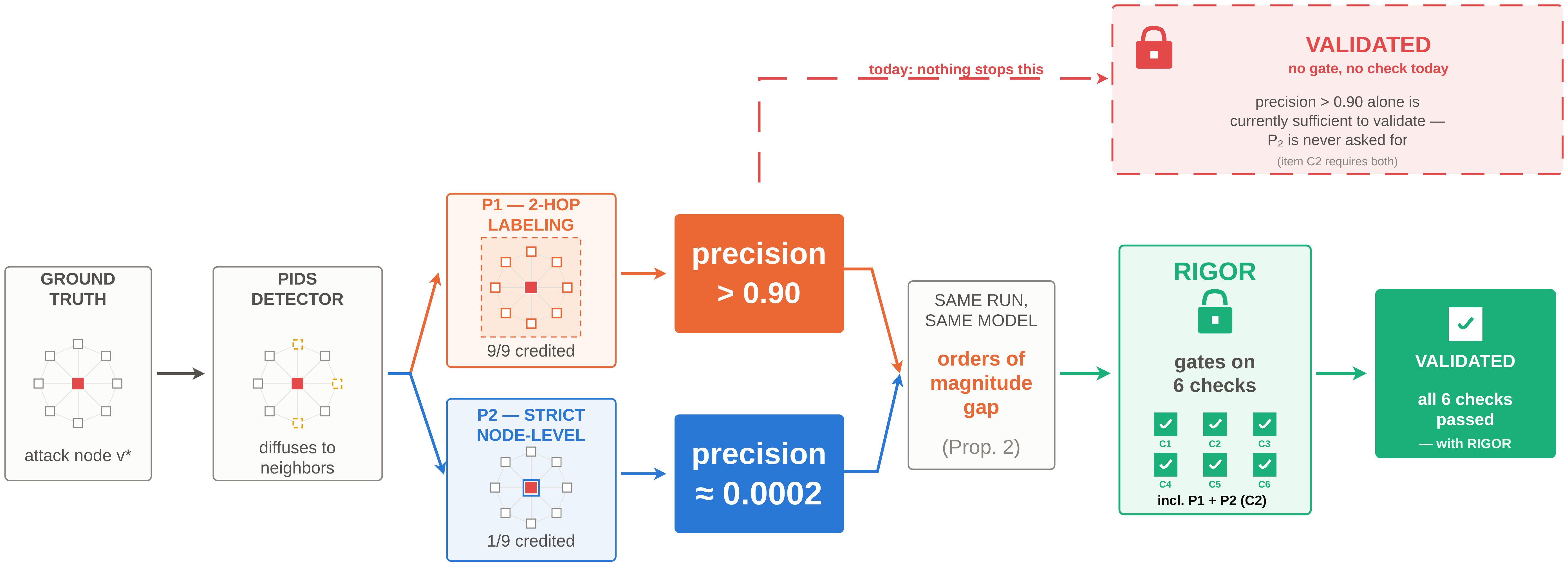}
\caption{How one evaluation convention manufactures the illusion. A PIDS detector's output on a provenance graph with true attack node $v^*$ (leftmost panel) is scored under two competing conventions: $P_1$ (2-hop labeling) credits the whole neighborhood shown, while $P_2$ (strict node-level) credits $v^*$ alone; on the same run and the same detector, the two diverge by orders of magnitude (Section~\ref{sec:formal}, Proposition~2). The top lane shows that no check currently in wide use requires $P_2$ to ever be computed before a system is considered validated. RIGOR (Table~\ref{tab:compliance-checklist}) closes this gap by gating validation on six critical checks, including disclosure of both $P_1$ and $P_2$ together (item C2).}
\label{fig:illusion-overview}
\end{figure}

To work around this, the field adopted a simple rule. A detection counts as correct whenever it falls within two hops of the true attack node. It does not need to hit that node exactly. This rule is why PIDS papers report rising F1 scores on the DARPA Transparent Computing (TC) benchmark. Several report scores above 0.90 \citep{Wang2022,UrRehman2024,Cheng2024}. This paper proves that the same rule inflates those numbers. The reasons are structural. They hold regardless of which system is evaluated. Figure~\ref{fig:illusion-overview} summarizes the whole mechanism. It shows the same detector output scored two different ways. It shows why no check used today catches the inflated number before a system is validated. It also shows how RIGOR closes that gap.

Three independent pieces of evidence support this claim. The first is the labeling rule itself, the ``2-hop TP criterion.'' Crediting any node within two hops of a true attack node inflates precision. We prove the margin is bounded by the mean size of the two-hop neighborhood around an attack node, with no assumption needed about how that neighborhood is distributed (Section~\ref{sec:formal}, Proposition~2). The second is reproducibility. An independent audit examined eight provenance-based IDS published at IEEE S\&P, USENIX Security, ACM CCS, and NDSS between 2020 and 2024. Not one of them is fully reproducible \citep{Abrar2025} (Section~\ref{sec:repro}). The third is robustness. Every provenance-based host IDS evaluated so far is defeated by structural mimicry attacks, at a 100\% success rate. These attacks leave the adversary's actual goal untouched. They only disguise the graph structure around it \citep{Goyal2023} (Section~\ref{sec:adversarial}).

None of these three problems is new by itself. Each has appeared before, in prior audits, preprints, and workshop papers. Prior work has not shown why the first problem reaches its exact magnitude. It has also not shown that all three are one mechanism, not three separate failures. This paper shows both. It makes three contributions. First, Proposition~2 gives a formal derivation of why the 2-hop TP criterion produces the exact inflation magnitude observed across four independent system--dataset pairs, not just the fact that inflation happens. Second, we give a formal account of the five evaluation protocols currently in use. We show exactly where and why they cannot be compared to one another (Section~\ref{sec:protocols}). Third, we prove that inflation, irreproducibility, and adversarial fragility are one problem that feeds itself, not three separate problems. Fixing any one alone leaves the other two in place, along with the incentive to fix them (Section~\ref{sec:synthesis}).

\subsection{Related Measurement Work}

\citet{Bilot2025b} come closest to this critique. They catalog nine evaluation shortcomings. One of them, Shortcoming SC1 (``Insufficient Detection Granularity''), says that labeling any node within two hops of a true attack node ``artificially inflates the number of nodes labeled as malicious.'' They illustrate it with a single example. A benign process that shares a library with a malicious one gets mislabeled as detected. This paper's Proposition~2 formalizes the same mechanism differently. It gives a closed-form, distribution-free bound, $1 \leq \mathbb{E}[\text{IF}] \leq \bar{b}_2/r$, where $\bar{b}_2$ is the mean size of the closed two-hop ball around a ground-truth attack node and $r$ is attack-recall. This is a general bound, not a single illustrative case, and it requires no assumption about how attack-node degree relates to the rest of the graph. Section~\ref{sec:empirical-validation} tests that bound first-party, at both the graph-structural and detector-output level. It uses five graphs that neither \citep{Bilot2025b} nor \citep{Bilot2025a} evaluates this way. SC1 is the only place in the literature we reviewed that names this effect as a defect. No bound like Proposition~2 appears there or anywhere else. \citep{Bilot2025a} (PIDSMaker) is a companion preprint from an overlapping set of authors. It is discussed separately in Section~\ref{sec:repro}, for its multi-seed instability results rather than for the labeling-granularity critique.

\citet{SuarezRoman2025} address a different problem. They propose SDTED, a structure- and depth-preserving tree-edit-distance metric related to the Weisfeiler--Lehman graph kernel. It compares \textit{reconstructed attack graphs} when graph-level precision and recall are uninformative. This work is complementary to ours, not overlapping. SDTED replaces the metric used to compare a reconstructed attack graph to ground truth. This paper shows why a different metric, 2-hop node-level precision, is structurally biased by the graph's average degree. This bias holds regardless of which similarity notion a system uses downstream. A PIDS could adopt SDTED for attack-graph reconstruction and still suffer the precision inflation this paper describes at the node-labeling stage. The two contributions target different stages of the evaluation pipeline.

This paper's broader point fits a wider tradition of methodological-rigor work in ML security. Headline PIDS numbers reflect evaluation-design choices as much as detection capability. \citet{Arp2022} catalog ten recurring experimental pitfalls in the ML-security literature. These include sampling bias, data snooping, and inappropriate baselines. Each one inflates reported performance regardless of the detector's architecture. The 2-hop TP criterion analyzed here is one specific instance of that same failure mode. We make it precise for provenance-graph intrusion detection, rather than treat it as just one example among many.

Another closely related study reproduces and replicates five graph-based network intrusion detection systems \citep{WangR2025}. These systems form a related but distinct class from the host-level PIDS studied here. The study reports metric variance of up to 40\%. This variance comes from undocumented preprocessing and threshold-setting choices. The authors call for more rigorous reporting. Their contribution is an empirical reproduction audit. It is not a closed-form account of why a specific convention biases the reported numbers. It also does not turn its recommendations into a checkable, itemized instrument like Table~\ref{tab:compliance-checklist}.

\subsection{Scope Boundary}

This paper is a measurement and methodology study. It is not a new system, and it is not a literature survey. It does not catalog PIDS architectures beyond what each system's evaluation protocol requires. Readers looking for that broader coverage should turn to the survey literature (e.g.\ the SoK of \citet{Inam2023}). This paper also does not address general dynamic-graph anomaly detection. The one exception is a claim it relies on: the continuous-time-versus-snapshot AUC gap discussed here. The reproducibility audit in Section~\ref{sec:repro} draws on eight systems examined by \citet{Abrar2025}. This paper does not re-audit them independently. It also does not test whether the $\bar{b}_2$ bound holds at a comparable, tight margin beyond DARPA-TC-scale graphs, on much larger or smaller enterprise deployments; the bound itself holds by construction on any graph (Proposition~2), but how closely a detector's observed inflation approaches it is an empirical question this paper answers only for the five graphs measured here. That margin would need to be re-measured on a different deployment's own graph.

\section{Formal Background}\label{sec:formal}

\subsection{Provenance Graphs}

\textbf{Definition 1 (Provenance Graph).} Following \citet{Ayoade2020}, we model host activity as a directed acyclic graph $G = (V, E, \lambda, \tau)$. $V$ contains the operating-system entities (processes, files, sockets, registry keys, users). $E \subseteq V \times V$ records the causal interactions between them. $\lambda: V \cup E \to \mathcal{L}$ labels each vertex and edge with its type (fork, read, write, execute, connect, send, receive). $\tau: E \to \mathbb{R}^+$ orders the edges in time. Being acyclic means no directed path can return to its own starting point ($\nexists\, v_0 \to v_1 \to \cdots \to v_k = v_0$), and $\tau$ respects that order along every path: $v_0 \to v_1 \to \cdots \to v_k$ implies $\tau(v_0,v_1) < \tau(v_{k-1},v_k)$.

\textbf{Definition 2 (PIDS).} A provenance-based intrusion detection system takes in this audit telemetry. It keeps a running graph model of host behavior. It raises an alert when the observed causal structure departs from what it has learned to be normal. Systems mainly differ in how they score that deviation. Some use learned graph embeddings (KAIROS \citep{Cheng2024}, FLASH \citep{UrRehman2024}, THREATRACE \citep{Wang2022}). Others use a hybrid pipeline that hands off to an LLM for investigation (SHIELD \citep{Sun2025}). All of them share the same provenance-graph input and the same detection goal. That shared basis is what makes their outputs comparable, at least in principle.

\textbf{DARPA Transparent Computing.} The DARPA Transparent Computing (TC) program \citep{DARPAIO2020} set the field's universal benchmark. Engagement 3 covers Linux and FreeBSD systems (CADETS, THEIA, TRACE, ClearScope, FiveDirections hosts). Engagement 5 adds further platforms. DARPA releases this data ``as-is'' and makes no warranty about its correctness, accuracy, or usefulness \citep{DARPAIO2020}. For Engagement 5, \citet{Abrar2025} report that an author confirmed the code and ground-truth data were permanently deleted, due to a server storage error. That loss makes E5 results for certain configurations permanently impossible to verify.

\subsection{Unified Anomaly Scoring Framework}\label{sec:unified-scoring}

\textbf{Definition 3 (Unified Scoring Framework).} We introduce a unifying framework that extends the edge-level DTDG formulation of TADDY \citep{Liu2022} to any target granularity. Any dynamic graph anomaly detection system can be described by the four-tuple $\mathcal{S} = (f, \mathcal{G}, \mathcal{A}, \theta)$: $f: \mathcal{U} \to \mathbb{R}$ is the \textit{scoring function}, mapping target elements (nodes, edges, subgraphs, or graph snapshots in $\mathcal{U}$) to real-valued anomaly scores; $\mathcal{G}$ is the \textit{graph representation} (DTDG, Discrete-Time Dynamic Graph, a sequence of snapshots, or CTDG, Continuous-Time Dynamic Graph, a stream of events); $\mathcal{A}$ is the \textit{anomaly measure} used to produce the scores (reconstruction error, deviation score, or hypersphere distance); and $\theta$ is the \textit{detection threshold} (a fixed percentile, an adaptive window, or a learned value). The threshold $\theta$ is specific to each system and is not part of the framework's fixed structure.

\begin{table}[!t]
\centering
\caption{Unified Scoring Framework Instantiation}
\label{tab:unified-scoring}
\footnotesize
\setlength{\tabcolsep}{3pt}
\renewcommand{\arraystretch}{1.14}
\begin{tabular}{@{}>{\raggedright\arraybackslash}p{0.1800\textwidth}>{\raggedright\arraybackslash}p{0.1800\textwidth}>{\raggedright\arraybackslash}p{0.1800\textwidth}>{\raggedright\arraybackslash}p{0.1800\textwidth}>{\raggedright\arraybackslash}p{0.1800\textwidth}@{}}
\toprule
\textbf{System} & \textbf{Scoring Function $f$} & \textbf{Representation $\mathcal{G}$} & \textbf{Anomaly Measure $\mathcal{A}$} & \textbf{Threshold $\theta$} \\
\midrule
THREATRACE \citep{Wang2022} & Neighborhood type mismatch probability & DTDG snapshot & Deviation score & 2-hop fixed \\
KAIROS \citep{Cheng2024} & Edge type prediction error & CTDG (TGN, Temporal Graph Network) & Reconstruction error & Adaptive window \\
MAGIC \citep{Jia2024} & GMAE (Graph Masked AutoEncoder) reconstruction loss & DTDG snapshot & Reconstruction error & Percentile \\
R-CAID \citep{Goyal2024b} & Root-cause distance deviation & DTDG (pseudo-graph) & Hypersphere distance & One-class SVM \\
SHIELD \citep{Sun2025} & Log-line reconstruction error & Event-level (log text; no graph construction); MAE & Reconstruction error & Anomaly-score threshold (strict node-level) \\
UNICORN \citep{Han2020} & WL histogram similarity & DTDG snapshot & Deviation score & Fixed \\
\bottomrule
\end{tabular}
\end{table}

\textit{SHIELD's reconstruction-error/threshold mechanism (columns 2--5 above) applies only to its window-level pre-filtering stage. The node/entity-level labels whose precision Table~\ref{tab:perf-comparison} reports come from prompting an LLM directly on the filtered evidence, not from thresholding an anomaly score \citep{Sun2025}.}

Table~\ref{tab:unified-scoring} applies Definition~3 to six major systems. It reveals a pattern that is easy to miss. The systems with the best published F1 (KAIROS, FLASH, R-CAID) each use a different anomaly measure. These measures are not interchangeable. Comparing all three on a single F1 score treats architecturally different scoring approaches as if they were the same thing. This is the first, and mildest, form of the evaluation-comparability problem documented in this paper.

\subsection{Graph Homophily, Heterophily, and the Precision Inflation Mechanism}\label{sec:heterophily}

\textbf{Definition 4 (Homophily Ratio).} For a graph $G = (V, E)$ with binary node labels $y: V \to \{0,1\}$, the \textit{homophily ratio} is
\begin{equation}
h = \frac{|\{(u,v) \in E : y_u = y_v\}|}{|E|} \tag{1}
\end{equation}
where $h = 1$ means perfect homophily and $h = 0$ means perfect heterophily. Applying this same idea to a single node's edges gives the \textit{local homophily ratio}: for $v \in V$ with neighborhood $\mathcal{N}(v)$ and degree $\deg(v) = |\mathcal{N}(v)|$,
\begin{equation}
h_{\text{local}}(v) = \frac{|\{u \in \mathcal{N}(v) : y_u = y_v\}|}{\deg(v)}. \tag{1a}
\end{equation}

\textbf{Assumption 1 (Constrained Attack Topology).} \textit{A single-entry-point Advanced Persistent Threat (APT) campaign, as modeled in the DARPA TC E3 engagement configurations, produces an attack subgraph $G_{\text{attack}} = (V_{\text{attack}}, E_{\text{attack}})$ with no lateral edges between attack nodes. In other words, $G_{\text{attack}}$ is itself a directed path, so $|E_{\text{attack}}| = |V_{\text{attack}}| - 1$.}

\textbf{Proposition 1 (Heterophily Guarantee).} \textit{In a provenance graph $G$ under active attack satisfying Assumption 1, for any malicious node $v^* \in V_{\text{attack}}$ with $\deg(v^*) \geq 1$, the local homophily ratio satisfies $h_{\text{local}}(v^*) \leq 1/\deg(v^*)$.}

\textit{Proof.} By Assumption 1, each attack node $v^* \in V_{\text{attack}}$ has at most one attack-node neighbor: its immediate predecessor on the attack path. So at most one term in the numerator of $h_{\text{local}}(v^*)$ can be nonzero, while the denominator is $\deg(v^*)$ by Definition 4. This gives $h_{\text{local}}(v^*) \leq 1/\deg(v^*)$. A campaign with branching factor $b>1$ allows $b$ attack-node neighbors instead of one, which loosens the bound to $h_{\text{local}}(v^*) \leq b/\deg(v^*)$. $\square$

\textit{Magnitude on the graphs this paper measures.} This bound depends only on $\deg(v^*)$, unlike the bound in Proposition 2. It is a direct per-node inequality, not a bound on an average across nodes, so it needs no representative-sample assumption. Table~\ref{tab:empirical-n2} (Section~\ref{sec:empirical-validation}) reports mean ground-truth attack-node degree, ranging from $18.1$ (PROVATTACK2) to $8{,}545.6$ (E3-CADETS). Evaluating the bound at these mean-degree values, as an order-of-magnitude anchor, gives $1/18.1 \approx 5.5\times10^{-2}$ and $1/8{,}545.6 \approx 1.2\times10^{-4}$. This anchor should be read with one caveat: because $1/\deg(v^*)$ is a convex function of degree, Jensen's inequality gives $\mathbb{E}[1/\deg(v^*)] \geq 1/\mathbb{E}[\deg(v^*)]$ whenever degree varies across the attack-node population, so plugging in the mean degree understates, rather than bounds, the typical value of $1/\deg(v^*)$ across attack nodes with below-average degree. The qualitative conclusion is unaffected by this caveat: Proposition~1 guarantees $h_{\text{local}}(v^*) \leq 1/\deg(v^*)$ for every individual attack node, and across all five graphs that per-node ceiling is small for the large majority of attack nodes, even though the single mean-degree figure above is illustrative rather than a bound on the population average.

This near-zero local homophily explains why standard GNN aggregation fails at attack nodes. A representation built mostly from benign neighbors drifts toward the benign distribution, no matter what features the attack node itself has. It is also the same structural property that the 2-hop TP labeling convention quietly exploits, as Section~\ref{sec:protocols} makes precise. Attack nodes are surrounded almost entirely by benign nodes. Counting any node within two hops of an attack node as a correct detection therefore credits the detector for flagging an enormous neighborhood that is mostly benign.

\section{Evaluation Protocol Formalism and the Precision Inflation Theorem}\label{sec:protocols}

Two evaluation conventions run through the PIDS literature. They produce performance numbers that cannot be compared to each other.

\textbf{Definition 5 (2-Hop TP Criterion, Protocol P1).} \textit{The evaluation convention used by THREATRACE \citep{Wang2022}, FLASH \citep{UrRehman2024}, and MAGIC \citep{Jia2024}.} Under P1, a node $v \in V_{\text{pred}}$ flagged by the detector counts as a true positive whenever \emph{any} attack node lies within two graph hops of it, not only when $v$ is itself part of the attack:
\begin{equation}
\text{TP}_{2h} = \{v \in V_{\text{pred}} : \exists v^* \in V_{\text{attack}}, d(v, v^*) \leq 2\} \tag{2}
\end{equation}

\textbf{Definition 6 (Strict TP Criterion, Protocol P2).} \textit{Strict node-level ground truth, as in SHIELD \citep{Sun2025} and the Aurora-framework labeling of \citet{Cai2026}.} P2 is stricter: it requires direct participation, so $v$ counts as a true positive only if $v$ itself belongs to the attack, with no tolerance for neighboring nodes:
\begin{equation}
\text{TP}_{s} = \{v \in V_{\text{pred}} : v \in V_{\text{attack}}\} \tag{3}
\end{equation}

\textbf{Proposition 2 (Precision Inflation Theorem).} \textit{For $v \in V$, let $B_2(v) = \{u \in V : d(u,v) \leq 2\}$ be the closed two-hop ball around $v$ (it includes $v$ itself), and let $b_2(v) = |B_2(v)|$. Let $\bar{b}_2 = \frac{1}{|V_{\text{attack}}|}\sum_{v^* \in V_{\text{attack}}} b_2(v^*)$ be the mean ball size over ground-truth attack nodes, and let $r = |V_{\text{attack}} \cap V_{\text{pred}}|/|V_{\text{attack}}|$ be the detector's recall on attack nodes. Then the precision inflation factor of Protocol P1 relative to Protocol P2 satisfies, in expectation, with no assumption on how attack nodes or their neighbors are distributed in $G$:}
\begin{equation}
1 \leq \mathbb{E}[\text{IF}] = \mathbb{E}\left[\frac{|\text{TP}_{2h}|}{|\text{TP}_{s}|}\right] \leq \frac{\bar{b}_2}{r} \tag{4}
\end{equation}

\textit{Proof (lower bound).} Take any $v \in \text{TP}_s$. By Definition~6, $v \in V_{\text{pred}}$ and $v \in V_{\text{attack}}$. Setting $v^* = v$ gives $d(v,v^*) = 0 \leq 2$, so $v \in \text{TP}_{2h}$ by Definition~5. Hence $\text{TP}_s \subseteq \text{TP}_{2h}$, so $|\text{TP}_{2h}| \geq |\text{TP}_s|$ and $\text{IF} \geq 1$ whenever $|\text{TP}_s| > 0$. This holds for every graph and every attack topology; it uses no part of Assumption~1.

\textit{Proof (upper bound).} By Definition~5, every $v \in \text{TP}_{2h}$ satisfies $d(v,v^*) \leq 2$ for at least one $v^* \in V_{\text{attack}}$, i.e.\ $v \in B_2(v^*)$. So $\text{TP}_{2h} \subseteq \bigcup_{v^* \in V_{\text{attack}}} B_2(v^*)$, and by the union bound, $|\text{TP}_{2h}| \leq \sum_{v^* \in V_{\text{attack}}} |B_2(v^*)| = |V_{\text{attack}}|\cdot\bar{b}_2$. This step makes no assumption about the degree of $v^*$, the degree of its neighbors, or how either relates to the rest of the graph; it only uses the union bound and the definition of $\bar{b}_2$ as the directly measured average over actual attack nodes. For the denominator, $|\text{TP}_s| = |V_{\text{attack}} \cap V_{\text{pred}}| = r\cdot|V_{\text{attack}}|$ by definition of $r$. Taking the ratio gives $\mathbb{E}[\text{IF}] \leq |V_{\text{attack}}|\cdot\bar{b}_2/(r\cdot|V_{\text{attack}}|) = \bar{b}_2/r$. Because $r \leq 1$ always, a detector with imperfect recall never does better than the perfect-recall bound: missing attack nodes shrinks the P2 denominator without shrinking the P1 numerator, so the inflation factor can only grow as recall drops. $\square$

\textit{Remark on bound tightness and estimation.} (i) \textit{Exactness.} Because $\bar{b}_2$ is the directly measured average two-hop ball size over the graph's own ground-truth attack nodes, the bound $\text{IF} \leq \bar{b}_2/r$ is exact for that graph and that attack population: it is a union bound on a measured quantity, not an approximation derived from summary degree statistics. It can never be ``violated'' by data that defines it; Table~\ref{tab:empirical-n2} should be read as quantifying $\bar{b}_2$ directly, not as a test of whether Proposition~2 holds. (ii) \textit{Worst-case, single-node version.} Replacing $\bar{b}_2$ with $\max_{v^*} b_2(v^*)$ gives a looser bound driven by the single largest two-hop ball, useful when a detector's recall concentrates on a few high-degree attack nodes rather than spreading evenly. (iii) \textit{Reference scale from degree moments.} When $\bar{b}_2$ has not been measured directly, the deduplicated degree moments $\langle k \rangle$ and $\langle k^2 \rangle$ of Definition~1 (not the raw, non-deduplicated $\bar{k} = |E|/|V|$) give a natural order-of-magnitude reference: on a locally tree-like graph with no triangles among a node's first- and second-hop neighbors, $b_2(v^*) - 1$ scales like $\langle k^2\rangle/\langle k\rangle \cdot \langle k\rangle \approx \langle k^2 \rangle$ for a degree-representative $v^*$. Section~\ref{sec:empirical-validation} reports $\langle k\rangle$ and $\langle k^2\rangle$ alongside $\bar{b}_2$ for all five graphs (Tables~\ref{tab:empirical-graphstats}--\ref{tab:empirical-n2}) and shows that this reference scale, unlike $\bar{k}^2$ computed from the raw event count, already brings the measured $\bar{b}_2$ within the same order of magnitude on four of five graphs.

\textbf{Numerical validation.} Graph size for ``the same'' DARPA TC dataset varies a lot across papers, depending on preprocessing and graph-construction choices. This is itself an instance of the comparability problem this paper documents. Take one concrete anchor. KAIROS's own published statistics \citep{Cheng2024} report $|V| = 690{,}105$ nodes and $32.4$ million edges for DARPA TC E3-Theia, giving a raw average degree $\bar{k} = |E|/|V| \approx 47$. This figure is reported here only to illustrate how much reported graph size varies across independently maintained pipelines for ``the same'' dataset; it is not, by itself, enough to compute Proposition~2's actual ceiling $\bar{b}_2$, which requires a direct two-hop measurement on ground-truth attack nodes (Section~\ref{sec:empirical-validation}), not a summary degree statistic from a third-party paper.

FLASH's published P1 precision of $\approx 0.95$ collapses to under $0.01$ under strict P2 relabeling. The peer-reviewed node-level re-implementation of \citep{Jiang2025} closely confirms this (FLASH precision $=0.0054$ on E3-CADETS: 13 true positives against 2{,}381 false positives). \citep{Bilot2025b}'s independent re-implementation confirms the same direction, at a less extreme magnitude (mean precision $0.02$--$0.10$ across the DARPA E3/E5 datasets, reaching $0.00$ in individual runs). \citep{Sun2025} reports the same order-of-magnitude collapse (a non-peer-reviewed preprint, not independently reproduced here). Together, these give an empirical inflation factor near 95 in the closest-matching independent measurement.

This paper's own first-party measurements (Section~\ref{sec:empirical-validation}, Tables~\ref{tab:empirical-graphstats}--\ref{tab:detector-level}) are what actually test Proposition~2's ceiling, since computing $\bar{b}_2$ requires the raw graph and ground-truth labels directly, not a third party's summary statistics. The ${\approx}95\times$ figure cited above sits comfortably inside the directly measured $\bar{b}_2/r$ ceiling on every graph this paper re-extracts (Section~\ref{sec:detector-level}), with wide margin.

EA-THGN \citep{Alotaibi2026} gives a fourth, independent confirmation. It is evaluated on the same CADETS host family under the same P1 criterion. Its authors state they follow ``the same node-level scoring protocol as FLASH and ThreaTrace: a malicious node is counted as detected if the node itself or any node within its 2-hop ancestor/descendant neighborhood is flagged.'' Under that protocol, a trivial count-based baseline in their own comparison table reaches F1 = 0.98. This is within 0.02 of FLASH's GNN-based F1 = 0.9727, and within 0.02 of EA-THGN's own best-configuration F1 = 0.9998.

EA-THGN's own published test-split statistics for this CADETS graph (357{,}826 nodes, 2{,}097{,}882 edges) give a raw average degree $\bar{k} \approx 5.9$, almost an order of magnitude below the $\bar{k} \approx 47$ computed above for KAIROS's E3-Theia graph from its own published statistics. As with that figure, $\bar{k}$ alone does not give Proposition~2's actual ceiling $\bar{b}_2$; no two-hop measurement is available from EA-THGN's own paper for this test split. The near-ceiling F1 pattern shows up anyway, independent of this paper's own $\bar{b}_2$ measurements: a detector this close to F1$\approx$1 under P1 needs almost no real discriminative signal beyond what the 2-hop tolerance already grants for free. This reproduces, on an unrelated architecture and dataset split, the same near-ceiling-under-P1 pattern first seen for THREATRACE and FLASH.

Unlike \citep{Cai2026}'s Aurora-based relabeling of KAIROS, FLASH, MAGIC, R-CAID, and THREATRACE, EA-THGN's own paper reports no strict, non-2-hop node-level precision for its CADETS/Theia/FiveDirections results. So no inflation factor comparable to FLASH's $\approx$95$\times$ can be computed for it here. This fourth case confirms that the near-ceiling F1 pattern keeps recurring, not an independently measured collapse magnitude.

The consequence is not that FLASH or EA-THGN are defective systems. It is that a claim like ``achieves precision 0.95 on DARPA TC E3'' means something fundamentally different from ``achieves precision 0.95 at correctly identifying which processes took part in the attack.'' The first is a claim about the 2-hop criterion. The second is the actual operational question. Empirically, the two differ by roughly two orders of magnitude.

\subsection{Three Further Protocols}

Three more protocols complete the evaluation landscape.

\textbf{Definition 7 (Aurora-Framework Labeling, Protocol P3).} \textit{Ground truth is assigned by the Aurora automated attack-execution framework \citep{Cai2026}, which instruments only the nodes that actually carried out attack actions.} Under P3, $v$ counts as a true positive exactly when $v \in V_{\text{Aurora}}$: the set of nodes the framework itself instrumented as executing attack-phase instructions. Labeling reproducibility then comes from the execution infrastructure, not from a human annotator's judgment. The trade-off is a mild false-negative skew compared to manual annotation: a node that was attack-adjacent but never directly instrumented by Aurora goes uncounted.

\textbf{Definition 8 (Window-Level Detection, Protocol P4).} \textit{Adopted by KAIROS \citep{Cheng2024}.} P4 shifts the unit of evaluation from nodes to time: a window $W_t \in \mathcal{W}$ is credited as a true positive whenever it contains at least one attack edge, i.e.\ $\exists e^* \in E_{\text{attack}} : e^* \in W_t$. Precision and recall are then reported per flagged window instead of per node. This is fine for alert triage, but too coarse to identify which process was actually responsible.

\textbf{Definition 9 (Graph-Level Classification, Protocol P5).} \textit{Adopted by UNICORN \citep{Han2020} and StreamSpot \citep{Manzoor2016}.} P5 goes coarser still, down to whole execution traces: trace $\mathcal{G}^{(i)}$ is a true positive iff $\mathcal{G}^{(i)} \in \mathcal{G}_{\text{attack}}$, the subset of traces containing at least one attack-phase event. Nothing in this protocol can localize the malicious process; it only says whether the trace as a whole was anomalous. That makes it the coarsest of the five.

\begin{table}[!t]
\centering
\caption{Evaluation Protocol Bias Analysis}
\label{tab:protocol-bias}
\footnotesize
\setlength{\tabcolsep}{1.8pt}
\renewcommand{\arraystretch}{1.14}
\begin{tabular}{@{}>{\raggedright\arraybackslash}p{0.1433\textwidth}>{\raggedright\arraybackslash}p{0.1433\textwidth}>{\raggedright\arraybackslash}p{0.1433\textwidth}>{\raggedright\arraybackslash}p{0.1433\textwidth}>{\raggedright\arraybackslash}p{0.1433\textwidth}>{\raggedright\arraybackslash}p{0.1433\textwidth}@{}}
\toprule
\textbf{Protocol} & \textbf{IF Range} & \textbf{Precision Bias} & \textbf{Recall Bias} & \textbf{Detection Granularity} & \textbf{Adopted By} \\
\midrule
P1: 2-hop TP & 1--$\bar{b}_2$ (first-party measurements range $2\times$--$8{,}409\times$, Section~\ref{sec:detector-level}) & Severe upward & Moderate upward & Neighborhood-level & THREATRACE, FLASH, MAGIC \\
P2: Strict node & 1 & None (reference) & None (reference) & Node-level & SHIELD \\
P3: Aurora & 1 & None & Slight downward & Node-level & PROVATTACK benchmark \citep{Cai2026} \\
P4: Window-level & N/A & Moderate upward & Slight upward & Window-level & KAIROS \\
P5: Graph-level & N/A & None & None & Graph-level & UNICORN, StreamSpot \\
\bottomrule
\end{tabular}
\end{table}

\textit{Comparing across protocols without normalization is not valid. Systems evaluated under P1 and P5 cannot be compared on F1 or precision.}

\subsection{Proposed Standardized Evaluation Protocol}\label{sec:standardized}

A PIDS evaluation needs to satisfy four requirements to support the precision and recall claims it reports.

\textbf{R1 (Protocol Disclosure).} Every published F1, precision, and recall figure must be accompanied by explicit identification of which protocol (P1 through P5 or a named equivalent) produced it. Figures produced under different protocols must not appear in the same comparison table without a methodological incomparability flag.

\textbf{R2 (Strict-Label Reporting).} Any system reporting P1-criterion precision above 0.50 must also report P2-criterion precision for the same dataset and configuration. Where P2 precision differs from P1 precision by more than 10 percentage points, both figures must appear in the abstract.

\textbf{R3 (Seed Independence).} Reported performance must include mean and standard deviation across at least five random seeds. Single-run results are insufficient. \citep{Bilot2025b}'s multi-seed reimplementation defines a threshold-independent metric, ADP ($\int_0^1 D(p)\,dp$, where $D(p)$ is the percentage of attacks detected at node-level precision $p$). They find THREATRACE's relative standard deviation in it ($\tilde{\sigma}_{\text{ADP}}$) reaching 143\% on E3-THEIA and 36\% on E3-CADETS across five seeds. This variability is as large as, or larger than, THREATRACE's own mean performance gain over predecessor systems.

\textbf{R4 (Adversarial Baseline).} Any system claiming production readiness must report performance against the \citet{Goyal2023} mimicry attack benchmark (Section~\ref{sec:adversarial}). A PIDS that has not been evaluated against mimicry attacks makes an implicit and unvalidated assumption about adversary behavior.

We package these four requirements as RIGOR: Reporting Instrument for Graph-based, Objective, Reproducible evaluation. RIGOR turns R1--R4 into a checkable instrument. It has six critical items and seven optional items (Table~\ref{tab:compliance-checklist}). It is released as a standalone, versioned checklist independent of this paper's own results (Data Availability statement), so it can be used to validate any PIDS directly. The checklist's own item codes are a separate numbering from Requirements R1--R4 above, and are kept visually distinct from them: C1--C6 for critical items, O1--O7 for optional items. C1, C2, and C3 operationalize R1, R2, and R3 directly. R4 becomes optional item O2. An adversarial evaluation strengthens a PIDS's validation, but given how few existing systems have one, we do not treat its absence alone as disqualifying. The remaining items (C4--C6, O1, O3--O7) extend the four requirements to artifact availability, labeling reproducibility, dataset diversity, and reporting hygiene. These are gaps this section's own audit surfaced but that R1--R4 alone do not cover.

\begin{table}[!ht]
\centering
\caption{RIGOR: Evaluation Compliance Checklist for Validating a Provenance PIDS}
\label{tab:compliance-checklist}
\footnotesize
\setlength{\tabcolsep}{3pt}
\renewcommand{\arraystretch}{1.14}
\begin{adjustbox}{max width=\textwidth}
\begin{tabular}{@{}>{\raggedright\arraybackslash}p{0.06\textwidth}>{\raggedright\arraybackslash}p{0.30\textwidth}>{\raggedright\arraybackslash}p{0.17\textwidth}>{\raggedright\arraybackslash}p{0.40\textwidth}@{}}
\toprule
\textbf{\#} & \textbf{Item} & \textbf{Class.} & \textbf{Verification Method} \\
\midrule
C1 & Evaluation protocol (P1--P5, or an equivalent) named explicitly & Critical & Check the ``Evaluation'' or ``Experimental Setup'' section for the protocol behind every reported precision/recall/F1 figure \\
C2 & If P1 is used, P2 is also reported (where artifacts permit) & Critical & Check the results table for both a P1-style and a P2-style figure on the same configuration \\
C3 & Seed independence: mean $\pm$ std over $\geq$5 seeds & Critical & Check for confidence intervals or a full per-seed table \\
C4 & Dataset preprocessing script publicly available & Critical & Check the artifact-availability statement and resolve the linked repository \\
C5 & Ground-truth labeling procedure described reproducibly & Critical & Check the ``Dataset'' section for enough detail to re-derive the same label set \\
C6 & Data/code availability statement matches in-text claims & Critical & Search the manuscript for every reference to ``the paper's repository'' and confirm each resolves to a named, linked location \\
O1 & Results on at least one non-DARPA-TC dataset & Optional & Check the datasets table for diversity \\
O2 & Adversarial or mimicry-style baseline evaluated & Optional & Check the adversarial evaluation section for a \citet{Goyal2023}-style test \\
O3 & Throughput and memory profile reported & Optional & Check the system evaluation section \\
O4 & Comparison against a standardized baseline suite (e.g.\ PIDSMAKER) & Optional & Check the related-work or baselines section \\
O5 & Concept drift acknowledged or evaluated & Optional & Check the limitations section \\
O6 & Exact seeds and full hyperparameter/config files published, not only mean $\pm$ std & Optional & Check the artifact for literal seed values and config files \\
O7 & Reference metadata complete (full author lists, DOIs) & Optional & Check the reference list \\
\bottomrule
\end{tabular}
\end{adjustbox}
\end{table}

\textit{Critical items (C1--C6) are necessary conditions. A venue that adopts RIGOR treats a PIDS evaluation missing any of them as incomplete, not as merely having room for improvement. Optional items (O1--O7) strengthen a PIDS's validation without individually blocking acceptance.} Table~\ref{tab:perf-comparison} (Section~\ref{sec:synthesis}) does not fully satisfy Requirements R2 and R3 for all systems surveyed. P2 figures are unavailable for systems without released artifacts. Mean $\pm$ standard deviation cannot be computed for systems whose published results are single-run and whose code cannot be re-executed. These gaps are themselves reproducibility failures, documented in Section~\ref{sec:repro}. Requirements R1--R4 are prospective standards for new evaluations. RIGOR (Table~\ref{tab:compliance-checklist}) is how they are checked in practice, at review time or before.

\section{Adversarial Robustness as an Evaluation-Design Failure}\label{sec:adversarial}

\subsection{The 100\% Evasion Finding}

There is no gentle way to present the \citet{Goyal2023} result. All five provenance-based host IDS in their evaluation were evaded, every time. Every single attack instance succeeded, against every one of the five systems tested: StreamSpot \citep{Manzoor2016}, UNICORN \citep{Han2020}, ProvDetector, Pagoda, and a full graph autoencoder. The attacks never changed what the adversary actually did. They only changed the structural context around the attack actions. StreamSpot is locality-sensitive. Benign subgraphs are injected next to attack nodes. This changes the local neighborhood signature without touching the attack's causal chain. UNICORN is distribution-sensitive. Benign substructures are injected to match the frequency histogram its HistoSketch embedding was trained on. This pulls the attack graph's embedding toward a benign cluster, again without altering its causal chain. ProvDetector is rarity-based. Common benign walk subsequences are inserted into attack paths. This pushes the rarity score below the alert threshold.

These attacks were validated on live systems, not only in graph-manipulation experiments. The authors also show that running several PIDS at once is no defense. A single attack strategy can satisfy every evaluated system's mimicry requirements at the same time. As of June 2026, the open-source benchmark released with this work \citep{Goyal2023} has still not been applied to KAIROS, FLASH, SHIELD, ORCHID, or any system published after 2023.

\subsection{Automated Evasion at Enterprise Scale}

PROVNINJA \citep{Mukherjee2023a} automates the evasion process that required manual analysis under the gadget-based approach of Goyal et al. Its key insight is that a provenance detector's feature space comes directly from its problem space. A feature perturbation must therefore correspond to a system call an attacker can actually execute, not an arbitrary modification. PROVNINJA works in three stages. First, it finds the most conspicuous events, the ones that deviate most from the statistical profile of a surrogate dataset of 86 production hosts over 13 months. Second, it modifies the attack graph in feature space to reduce that deviation. Third, it translates those modifications into realizable system call sequences using constraint satisfaction. Against path-based and graph-based embedding detectors, it cuts detection rates by up to 59\% under black-box conditions, and by more under white-box conditions.

\subsection{Training-Time Threats}

Bojchevski and G\"unnemann \citep{Bojchevski2019} show that the node-embedding methods behind most GNN-based PIDS pipelines (DeepWalk \citep{Perozzi2014}, LINE \citep{Tang2015}, node2vec \citep{Grover2016}) are vulnerable to data poisoning. It takes only a small number of adversarial edge changes. On the PolBlogs benchmark (a political-blog hyperlink network, not a citation network), adding just 6\% more edges lowers DeepWalk-based node classification F1 by more than 23 percentage points. The effect carries over to node2vec, spectral embedding, and GCN classifiers trained on the same perturbed graph. It is smaller, though, on the citation-network benchmarks (Cora, Citeseer) they also test. This finding should generalize to provenance graphs in direction. Its exact size there has not been verified.

\subsection{The Certification Gap}

Every system evaluated in the broader PIDS literature faces only a non-adaptive adversary on a fixed dataset. R-CAID's root-cause embedding is the one exception with real empirical robustness. On the Theia dataset, it reaches AUC = 0.94 under a full white-box gradient adversary, only modestly down from its AUC = 0.99 passive baseline. The authors separately report a vanilla GNN baseline dropping to AUC = 0.65 under the same attack on the Trace dataset. The two figures come from different datasets, though, not a matched comparison. This only suggests R-CAID's relative robustness. It does not measure the actual margin. Neither figure is certified robustness. There is no formal bound on what perturbation budget the system can survive. No system in the reviewed literature offers bounds like the $\ell_\infty$ certified robustness used for image classifiers.

Certifying robustness for provenance graphs raises three challenges specific to this domain, with no direct equivalent in image classification. The perturbation space is discrete. A valid perturbation is a system call sequence an adversary can actually execute, not an arbitrary real-valued change. Certification also has to hold dynamically. A provenance graph keeps evolving, and a bound that holds at time $t$ may not hold at $t+\Delta$. The adversary model has to be adaptive too. It must bound an adversary's regret under a given alert-observation budget, not just a static adversary's error. No existing work addresses all three at once.

\subsection{Synthesis: Adversarial Robustness as an Evaluation-Design Failure}\label{sec:adv-synthesis}

Read together, these findings point to one structural diagnosis, not a list of individual system weaknesses: \textbf{the environments used to validate PIDS do not model the adversaries these findings describe}. DARPA TC is a fixed, non-adaptive dataset, with no mimicry injection and no poisoning phase. Systems optimized for F1 on that benchmark are, by construction, unprepared for the threat models described above. R-CAID's empirical white-box robustness (AUC = 0.94) is the exception that proves the rule. It is the only system in the literature surveyed here with a quantified adversarial evaluation, and it still has no certified bounds.

\section{Reproducibility Analysis}\label{sec:repro}

Section~\ref{sec:protocols} defines what correct measurement should look like. This section documents what the actual measurement record looks like. The gap between the two is not theoretical. Eight systems were published at premier security venues between 2020 and 2024. Not one of them is fully reproducible.

Several headline figures cited throughout this paper come from sources that have not gone through full peer review. These include precision inflation under P2 relabeling from \citep{Sun2025} (a non-peer-reviewed preprint), PROVATTACK strict-label results from \citep{Cai2026} (an NDSS PRISM 2026 workshop paper), and the multi-seed instability results from PIDSMAKER \citep{Bilot2025a}. Two of these three claims no longer rest solely on those sources. Section~\ref{sec:detector-level} reports first-party P1/P2 reruns of four detectors, on graphs the present authors re-extracted themselves and pipelines they re-executed themselves. These reruns independently confirm both the PROVATTACK-style near-total failure and the multi-seed instability. Proposition 2 itself does not depend on any of these sources. Only its detector-level corroboration would need a second look if a cited preprint is substantially revised or retracted before peer review completes.

\subsection{Zero-of-Eight: Documented Evidence}

\citet{Abrar2025}'s reproducibility audit examined eight provenance-based IDS published at IEEE S\&P, USENIX Security, ACM CCS, and NDSS between 2020 and 2024. None of them are fully reproducible.

\textbf{FLASH \citep{UrRehman2024}:} The published repository contains pipeline configurations inconsistent with the paper's description. The Word2Vec component described in the text is absent from the provided code. The XGBoost components are missing. Reproduced dataset sizes are inconsistent with the paper. Classification: Type A (code unavailability) and Type C (evaluation discrepancy).

\textbf{AirTag:} Missing ground truth labels and evaluation scripts for the UDataset configuration. Classification: Type A and Type B (data unavailability).

\textbf{Atlas:} Entity counts in the authors' Table 4 are inconsistent between the paper text and the code output; the authors were contacted and did not respond within the review window. Classification: Type C.

\textbf{MAGIC:} Partial Jupyter notebooks are provided; training file paths for the OpTC configuration are missing, making the OpTC results unreproducible from the artifact. Classification: Type A.

\textbf{KAIROS \citep{Cheng2024}:} A file generation bug in the E5 evaluation produces incorrect labeling for CADETS, Theia, and ClearScope configurations. The E3-only configuration reproduces; the E5 configuration does not. One author confirmed in correspondence that the code and ground truth data for certain E5 configurations were deleted when a server suffered a storage error. This renders those results permanently unverifiable. Classification: Type B and Type C.

\textbf{THREATRACE \citep{Wang2022}:} Two separate instances of train/test data snooping were found in the released training scripts \citep{Abrar2025}. First, the DARPA TC Engagement 3 script checks each model against the test set \textit{during} training and discards checkpoints that perform poorly there. Turning off this test-set peeking causes a clear performance drop: F1 = 0.44 on E3 Theia, F1 = 0.00 on TRACE, F1 = 0.54 on CADETS, F1 = 0.40 on Five Directions. These corrected figures are what matters operationally. The originally reported F1 = 0.93 is an artifact of the peeking. Second, and separately, the Unicorn SC-1 evaluation script draws its validation set from ten attack graphs sampled from the same twenty-five-graph pool used for testing. This is an independent overlap that affects the Unicorn-family results, not the DARPA TC figures above. Classification: Type C (evaluation contamination).

The permanently lost KAIROS E5 ground truth deserves its own mention. This is not a methodological failure. It is an infrastructure accident. The operational consequence is the same, though. Published E5 results for certain configurations are permanently unverifiable. The numbers exist in published papers. They get cited by later work. No researcher can confirm or refute them.

\textbf{Reconciling with the PIDSMaker/\citet{Bilot2025b} reimplementation.} \citet{Bilot2025b} independently reimplemented eight systems in their own standardized pipeline. Per dataset and across five seeds, they report mean/min/best node-level precision and their own threshold-independent ADP metric (their Tables 4--6), not a simple pass/fail reproduction verdict. Under this node-level, non-2-hop evaluation, mean precision collapses to at or near zero for THREATRACE, NodLink, MAGIC, and FLASH on most DARPA E3/E5 configurations (e.g.\ THREATRACE: relative ADP standard deviation $\tilde{\sigma}_{\text{ADP}}=36\%$ on E3-CADETS and $143\%$ on E3-THEIA; their Table~4). A lucky single seed can still spike close to the originally published figures, though. This points in the same direction as \citet{Abrar2025}'s ``zero of eight fully reproducible'' finding, without formally settling it. \citet{Abrar2025}'s definition of ``fully reproducible'' also requires code availability, ground-truth availability, and no evaluation contamination (Table~\ref{tab:repro-failures}). These are criteria that \citet{Bilot2025b}'s precision/ADP re-evaluation does not itself check. The two studies' headline numbers can look like they disagree when quoted out of context. Read against their own metrics, they actually agree.

\begin{table}[!ht]
\centering
\caption{Reproducibility Failure Mode Taxonomy}
\label{tab:repro-failures}
\footnotesize
\setlength{\tabcolsep}{3pt}
\renewcommand{\arraystretch}{1.14}
\begin{tabular}{@{}>{\raggedright\arraybackslash}p{0.2250\columnwidth}>{\raggedright\arraybackslash}p{0.2250\columnwidth}>{\raggedright\arraybackslash}p{0.2250\columnwidth}>{\raggedright\arraybackslash}p{0.2250\columnwidth}@{}}
\toprule
\textbf{Type} & \textbf{Definition} & \textbf{Systems Affected} & \textbf{Remediation} \\
\midrule
A: Code unavailability & Provided code is incomplete, non-functional, or inconsistent with the paper description & FLASH, AirTag, MAGIC & Mandatory artifact evaluation at submission; Docker container requirement \\
B: Data unavailability & Ground truth labels, raw data, or processed datasets are unavailable or permanently lost & AirTag, KAIROS (E5) & Shared pre-processed DARPA TC with fixed splits; storage redundancy requirement \\
C: Evaluation contamination & Evaluation protocol introduces data leakage, incorrect labeling, or implicit train-test overlap & THREATRACE, Atlas, KAIROS (E5 labeling bug) & P1/P2 protocol disclosure (Requirement R1); public evaluation script review \\
D: Quantified instability & Published figures are single-run results; multi-seed evaluation reveals variability exceeding performance margin over baselines & THREATRACE ($\tilde{\sigma}_{\text{ADP}}$ = 143\% on E3-Theia, 36\% on E3-CADETS, \citep{Bilot2025b}); \textbf{first-party (Section~\ref{sec:detector-level})}: FLASH on E3-Theia (IF$_{\text{empirical}}$ spread 152.7\% across seeds, the largest recorded in this study) and MAGIC on E3-Theia (spread 116.0\%) & Requirement R3: mean $\pm$ std over $\geq$5 seeds mandatory \\
\bottomrule
\end{tabular}
\end{table}

\subsection{PIDSMAKER Quantification and PROVATTACK Resolution}

PIDSMAKER \citep{Bilot2025a} is the most useful response so far to the evaluation-instability problem. It is a unified framework that implements eight systems (THREATRACE, NODLINK, MAGIC, KAIROS, FLASH, R-CAID, ORTHRUS, VELOX) through YAML configuration files, with standardized preprocessing and ground-truth labels. Using this framework, the companion evaluation study \citep{Bilot2025b} reports THREATRACE's relative ADP standard deviation across five seeds reaching $\tilde{\sigma}_{\text{ADP}}=143\%$ on E3-THEIA and $36\%$ on E3-CADETS. This variability is as large as, or larger than, the improvement margin THREATRACE originally claimed over its predecessors.

\citet{Cai2026} introduce the PROVATTACK benchmark, using the Aurora automated attack-emulation framework (Definition~7) to generate controlled, reproducible APT traces. On PROVATTACK1 under this labeling (an NDSS PRISM 2026 workshop paper, not independently reproduced here), FLASH reaches 0.020\% precision (55.0\% recall). KAIROS and R-CAID both register 0\% precision and 0\% recall, detecting nothing at all under strict labeling. MAGIC and THREATRACE reach 100\% recall but only 0.080\% and 0.023\% precision, respectively. On the harder PROVATTACK2 configuration, ORTHRUS reaches 36.36\% precision (9.09\% recall). This is the best precision figure reported across either benchmark, and the only result that even comes close to being operationally useful, though still far from it.

\textbf{First-Party Corroboration (Test 3/Test 4 Reruns).} Independently of \citep{Bilot2025a} and \citep{Cai2026}, the present authors re-ran THREATRACE, MAGIC, KAIROS, and FLASH under both P1 and P2 labeling. This covered the five canonical graphs of Table~\ref{tab:empirical-graphstats} (three DARPA TC E3 hosts and the two PROVATTACK chains), across three random seeds each (Section~\ref{sec:detector-level} reports the full 20-configuration table). Two of the findings cited above are directly confirmed by this rerun.

First, KAIROS's near-total failure under strict labeling is not limited to the single PROVATTACK1 configuration \citep{Cai2026} reports. This first-party rerun also covered E3-FiveDirections, a sixth dataset that feeds into this finding but that Table~\ref{tab:detector-level} does not otherwise report. Across all six datasets, KAIROS registers zero true positives under P2 (tp$_{P2}=0$) in 10 of 18 runs (55.6\%). This includes all three seeds on PROVATTACK1 and E3-FiveDirections, and two of three seeds each on E3-CADETS and PROVATTACK2. Only on E3-ClearScope does it detect anything consistently (32.7\%--36.6\% P2 recall across seeds). Restricted to only the five canonical datasets Table~\ref{tab:detector-level} reports (dropping E3-FiveDirections, which that table does not cover), the same failure count is 7 of 15 runs (46.7\%). The two percentages describe the same underlying failure pattern over different denominators, five canonical datasets versus six including E3-FiveDirections, not two different or conflicting measurements.

Second, the multi-seed instability \citep{Bilot2025b} measured for THREATRACE ($\tilde{\sigma}_{\text{ADP}} = 143\%$ on E3-Theia) shows up here too, and is even larger. FLASH's IF$_{\text{empirical}}$ on E3-Theia ranges from $\times$590.6 to $\times$4{,}347.4 across three seeds (a 152.7\% spread, driven by a $68\times$ collapse in flagged nodes between seeds). MAGIC's ranges from $\times$2{,}513.7 to $\times$9{,}724.4 on the same host (116.0\% spread). Both exceed the improvement margin either system claims over its predecessors.

These two results are added to Table~\ref{tab:repro-failures}'s Type D row. They came as a byproduct of the detector-level Proposition 2 validation reported next (Section~\ref{sec:detector-level}), not from a dedicated reproducibility audit. They corroborate the mechanism \citep{Bilot2025b} and \citep{Cai2026} already document. They are not an independent replication of those studies' own pipelines.

\textbf{Empirical Finding EF-1 (2-hop TP Criterion Demonstrated as Artifact).} Three independent lines of evidence show that the 2-hop TP criterion is an evaluation artifact: \citep{Abrar2025}, \citep{Sun2025}, and \citep{Cai2026} (see the sourcing note above for the latter two). Proposition 2 (Section~\ref{sec:protocols}) gives the formal derivation for the inflation magnitude. The community has not adopted P2 as a required standard yet. Papers published after SHIELD (2025) still use P1 alone. The recommendation follows directly. Papers reporting P1-only results should also be required to report P2.

The zero-of-eight reproducibility rate is not evidence of individual negligence. It is the predictable outcome of a field with no mandatory artifact evaluation at its premier venues. This is an infrastructure problem that needs institutional action to fix, not individual effort.

\section{Quantitative Synthesis}\label{sec:synthesis}

\begin{table}[!t]
\centering
\caption{Provenance PIDS Performance: Published vs. Strict/Corrected, by Evaluation Protocol}
\label{tab:perf-comparison}
\scriptsize
\setlength{\tabcolsep}{1.8pt}
\renewcommand{\arraystretch}{1.08}
\begin{adjustbox}{max width=\textwidth}
\begin{tabular}{@{}>{\raggedright\arraybackslash}p{0.14\textwidth}>{\raggedright\arraybackslash}p{0.10\textwidth}>{\raggedright\arraybackslash}p{0.10\textwidth}>{\raggedright\arraybackslash}p{0.20\textwidth}>{\raggedright\arraybackslash}p{0.22\textwidth}@{}}
\toprule
\textbf{System} & \textbf{Year} & \textbf{Protocol} & \textbf{Published F1/AUC} & \textbf{Strict/Corrected} \\
\midrule
StreamSpot \citep{Manzoor2016} & 2016 & P5 & \textasciitilde{}0.90 AUC & -- \\
UNICORN \citep{Han2020} & 2020 & P5 & F1\textasciitilde{}0.94--0.99 & -- \\
THREATRACE \citep{Wang2022} & 2022 & P1 & F1=0.93 & F1=0.44 \citep{Abrar2025} \\
MAGIC \citep{Jia2024} & 2024 & P1 & F1=0.95 & \textasciitilde{}0\% \citep{Cai2026} \\
KAIROS \citep{Cheng2024} & 2024 & P4 & F1=0.92--1.00 & 0\% \citep{Cai2026} \\
FLASH \citep{UrRehman2024} & 2024 & P1 & F1=0.91--0.97 & <0.01 \citep{Sun2025} \\
R-CAID \citep{Goyal2024b} & 2024 & P2 approx. & AUC=0.99 & 0\% recall, 0\% precision \citep{Cai2026} \\
SHIELD \citep{Sun2025} & 2025 & P2 \citep{Jiang2025} & Prec=0.9845 & Prec=0.9845 (self-reported; not independently reproduced) \\
GNNFormer \citep{Yang2026b} & 2026 & P1 & F1=0.98--1.00 & Not independently re-evaluated \\
EA-THGN \citep{Alotaibi2026} & 2026 & P1 & F1=0.94--0.9998 & Not independently re-evaluated \\
Cai2026 (PROVATTACK) \citep{Cai2026} & 2026 & P3 & \textasciitilde{}0\% precision for FLASH, KAIROS, R-CAID, MAGIC, THREATRACE & \textasciitilde{}0\% precision for the same five; ORTHRUS the exception at 36.36\% (PROVATTACK2) \\
\bottomrule
\end{tabular}
\end{adjustbox}
\end{table}

\textit{Comparisons across P1 and P2/P3 rows are not methodologically valid (Section~\ref{sec:protocols}). Do not compare F1 figures across protocol boundaries. SHIELD's DARPA-E3 ground truth follows the same strict, report-based node selection as ORTHRUS \citep{Jiang2025}, not the 2-hop convention it explicitly avoids \citep{Sun2025}. Its precision figure is nonetheless self-reported and has not been independently reproduced.}

\begin{figure}[!t]
\centering
  \includegraphics[width=\textwidth]{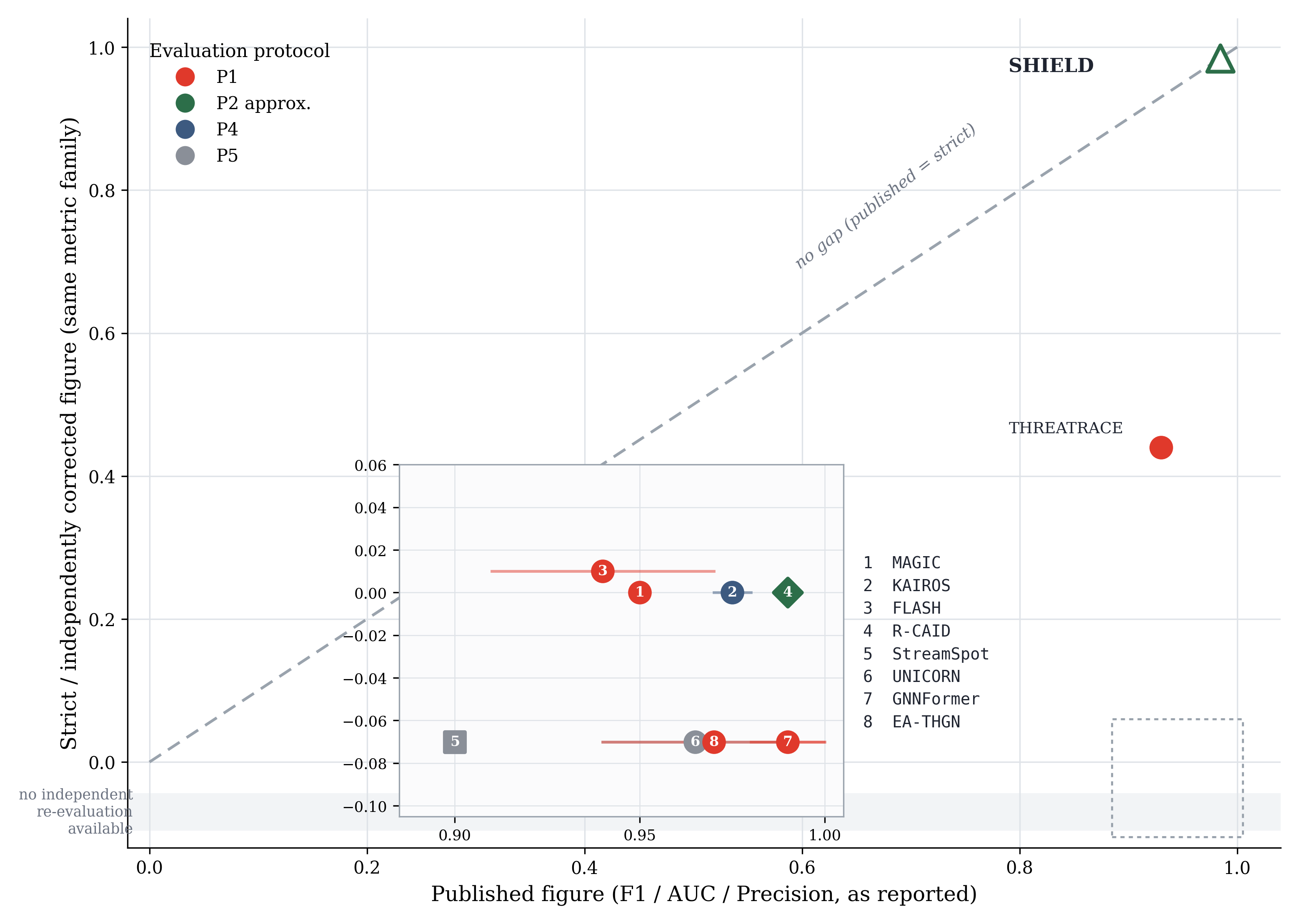}
\caption{Published metric (x-axis) versus its strict or independently corrected value (y-axis), for every system in Table~\ref{tab:perf-comparison}. The dashed diagonal marks no gap. THREATRACE and, in the inset, MAGIC (1), KAIROS (2), FLASH (3), and R-CAID (4) collapse toward the bottom, matching the reproducibility failures in Table~\ref{tab:repro-failures} and the strict-labeling results in Section~\ref{sec:detector-level}. SHIELD sits on the diagonal, but for a specific reason: both its published and strict figures are self-reported under the same strict, ORTHRUS-style labeling \citep{Jiang2025}, and neither has been independently reproduced. Read its position as ``no known gap,'' not as confirmed reproducibility. StreamSpot (5), UNICORN (6), GNNFormer (7), and EA-THGN (8) have no independent re-evaluation at all; they sit along the bottom margin for reference only. Horizontal bars mark published ranges, where Table~\ref{tab:perf-comparison} reports one. F1, AUC, and precision are not comparable across protocols (Section~\ref{sec:protocols}), so only a system's own distance from the diagonal is meaningful, not comparisons between systems.}
\label{fig:perf-repro}
\end{figure}

\textbf{S3 (Evaluation validity dominates headline numbers).} Three facts point the same way. THREATRACE's corrected F1 is 0.44 \citep{Abrar2025}. FLASH's P2 precision is below 0.01, confirmed independently by \citep{Bilot2025b}'s node-level benchmarking and also reported in the SHIELD preprint \citep{Sun2025}. The zero-of-eight reproducibility rate adds a third (Section~\ref{sec:repro}). Together, they mean the ranking suggested by published F1 columns is unreliable until the numbers are normalized to the same protocol. Table~\ref{tab:perf-comparison} is this paper's main synthesis evidence for that claim.

This field faces three problems at once. Its benchmark numbers are inflated by evaluation artifacts (the P1-versus-P2 inflation factor measured at $2\times$--$8{,}409\times$ across five graphs and four detectors, Section~\ref{sec:detector-level}). They are unverifiable because of reproducibility failures (zero of eight systems fully reproducible, \citep{Abrar2025}). And they are largely irrelevant against an adversary who has seen the detector (100\% evasion under mimicry attacks, \citep{Goyal2023}). These three problems reinforce each other. Inflated numbers remove the pressure to fix reproducibility. Broken reproducibility blocks anyone from correcting the inflated numbers. Adversarial vulnerability means even corrected numbers overstate real-world security against an adaptive adversary. Fixing any one of these in isolation leaves the other two in place.

\section{First-Party Empirical Validation}\label{sec:empirical-validation}

Sections~\ref{sec:protocols} and~\ref{sec:synthesis} support Proposition 2 with third-party measurements. These include KAIROS's and EA-THGN's own published graph statistics, and the node-level re-implementations in \citep{Jiang2025,Bilot2025b,Cai2026}. This section reports first-party measurements instead, computed by the present authors directly from raw provenance graphs, with no detector involved. There are two measurements. The first is a direct recount of $\bar{k}$ and $k_{\max}$ (Definition 1) on five graphs. The second is a direct geometric measurement of $|\mathcal{N}_2(v^*)|$ for every ground-truth attack node $v^*$ in those graphs, using breadth-first search rather than a detector's output. Neither measurement depends on a trained model. Both therefore isolate the graph-structural part of Proposition 2 from anything a system's architecture, training procedure, or random seed could introduce. The five graphs are the DARPA TC E3 CADETS, THEIA, and ClearScope hosts (full train+test graphs, extracted from the PIDSMAKER-preprocessed database dumps \citep{Bilot2025a}) and the two PROVATTACK Aurora-framework releases used elsewhere in this paper \citep{Cai2026} (PA1: chain 11/DeputydogCampaign; PA2: chain 21/IcedID). Degree follows the deduplicated, undirected simple neighbor relation in Definition 1. $E \subseteq V \times V$ is a set, so a repeated event between the same ordered node pair, or a reciprocal pair of directed events, counts as one edge in $\mathcal{N}(v)$. $\bar{k} = |E|/|V|$, by contrast, counts each raw provenance event once. This matches KAIROS's and EA-THGN's own published statistics in Section~\ref{sec:protocols}. Scripts and per-node output are in the paper's data and code repository (Data Availability statement).

\subsection{Graph Statistics, Recomputed}

\begin{table}[!ht]
\centering
\caption{First-Party Graph Statistics (Recomputed from Raw Provenance Data). $\bar{k} = |E|/|V|$ is the raw, non-deduplicated event count per node, matching how KAIROS and EA-THGN report their own graph statistics; it does not match Definition~1's degree. $\langle k\rangle$ and $\langle k^2\rangle$ are the first and second moments of the deduplicated, undirected simple-graph degree of Definition~1, computed by rebuilding each graph's adjacency structure directly (same procedure as $k_{\max}$). $\bar{k}^2$ is reported as a reference scale only, not as Proposition~2's ceiling; that ceiling, $\bar{b}_2$, is reported per dataset in Table~\ref{tab:empirical-n2}.}
\label{tab:empirical-graphstats}
\scriptsize
\setlength{\tabcolsep}{2.2pt}
\renewcommand{\arraystretch}{1.1}
\begin{adjustbox}{max width=\textwidth}
\begin{tabular}{@{}lrrrrrr@{}}
\toprule
\textbf{Dataset/Host} & \textbf{$|V|$} & \textbf{$|E|$} & \textbf{$\bar{k}$ (raw)} & \textbf{$\langle k\rangle$ (dedup.)} & \textbf{$\langle k^2\rangle$ (dedup.)} & \textbf{$k_{\max}$} \\
\midrule
E3-CADETS & 2{,}615{,}632 & 36{,}484{,}667 & 13.95 & 4.34 & 580{,}496.5 & 871{,}610 \\
E3-THEIA & 1{,}249{,}481 & 44{,}366{,}117 & 35.51 & 7.68 & 70{,}723.7 & 142{,}132 \\
E3-ClearScope & 292{,}216 & 18{,}316{,}129 & 62.68 & 3.67 & 11{,}167.5 & 32{,}577 \\
PROVATTACK1 (PA1) & 401{,}080 & 1{,}037{,}758 & 2.59 & 3.48 & 206{,}291.5 & 258{,}356 \\
PROVATTACK2 (PA2) & 374{,}319 & 976{,}416 & 2.61 & 3.51 & 220{,}329.3 & 258{,}356 \\
\bottomrule
\end{tabular}
\end{adjustbox}
\end{table}

Table~\ref{tab:empirical-graphstats} adds a fifth, first-party data point to the comparability problem documented in the ``Numerical validation'' paragraph of Section~\ref{sec:protocols}. This paper's own E3-Theia extraction gives $\bar{k} \approx 35.5$, against KAIROS's published $\bar{k} \approx 47$ on what is nominally the same host. Its E3-CADETS extraction gives $\bar{k} \approx 13.95$, against EA-THGN's published $\bar{k} \approx 5.9$, again on what is nominally the same host. Neither divergence is an error. Both prior figures are internally consistent, self-computed statistics from independently maintained pipelines. But a third, self-produced pipeline yields a third pair of $(\bar{k}, |V|, |E|)$ values for datasets carrying identical names. This shows that the comparability failure is systemic, not an isolated discrepancy between two papers.

The gap between $\bar{k}$ (raw) and $\langle k\rangle$ (dedup.) is itself informative. $\bar{k}$ counts every raw provenance event, including repeated events between the same pair of entities; $\langle k\rangle$ counts each distinct neighbor once, matching Definition~1. On E3-ClearScope, $\bar{k} \approx 62.68$ against $\langle k\rangle \approx 3.67$: a factor of $17\times$, meaning the typical ClearScope edge is one of roughly seventeen repeated events between the same two entities. $\langle k^2\rangle$ is several orders of magnitude above $\langle k\rangle^2$ on every graph (e.g.\ CADETS: $\langle k^2\rangle \approx 580{,}496.5$ against $\langle k\rangle^2 \approx 18.9$), confirming directly, from first moments alone and before any attack-node data enters the picture, that these are heavy-tailed degree distributions for which a single average-degree figure is a poor summary. Section~\ref{sec:empirical-validation} uses $\langle k^2\rangle$, not $\bar{k}^2$, as the natural reference scale for the two-hop ball size measured next (Remark~(iii) on Proposition~2).

\subsection{Direct Geometric Validation of Proposition 2}

\begin{table}[!ht]
\centering
\caption{Direct Geometric Measurement of $b_2(v^*)$ on Ground-Truth Attack Nodes, the Quantity Proposition~2's $\bar{b}_2$ Averages. ``deg.\ bias'' is the mean degree of ground-truth attack nodes divided by the graph's own raw $\bar{k}$. ``mean $|\mathcal{N}_2|$'' and ``median $|\mathcal{N}_2|$'' are the script-measured two-hop neighborhood size \emph{excluding} $v^*$ itself, so $\bar{b}_2 = \text{mean}\,|\mathcal{N}_2| + 1$; at this scale the $+1$ is numerically negligible. ``mean$/\bar{k}^2$'' compares to the raw-event-count reference scale of Table~\ref{tab:empirical-graphstats}; ``mean$/\langle k^2\rangle$'' compares to that table's deduplicated second degree moment, the reference scale Remark~(iii) on Proposition~2 identifies as the more natural one. Neither ratio is a test of Proposition~2 itself (Remark~(i)): $\bar{b}_2$ is measured directly here, so the bound $\text{IF}\leq\bar{b}_2/r$ cannot be violated by this table's own numbers.}
\label{tab:empirical-n2}
\scriptsize
\setlength{\tabcolsep}{1.8pt}
\renewcommand{\arraystretch}{1.1}
\begin{adjustbox}{max width=\textwidth}
\begin{tabular}{@{}lrrrrrrrr@{}}
\toprule
\textbf{Dataset} & \textbf{$n_{\text{attack}}$} & \textbf{mean deg.} & \textbf{deg. bias} & \textbf{mean $|\mathcal{N}_2|$} & \textbf{median $|\mathcal{N}_2|$} & \textbf{mean$/\bar{k}^2$} & \textbf{mean$/\langle k^2\rangle$} & \textbf{\% $>\bar{k}^2$} \\
\midrule
E3-CADETS & 72 & 8{,}545.6 & $612.6\times$ & 132{,}834.6 & 25{,}303.5 & $682.7\times$ & $0.229\times$ & 69.4\% \\
E3-THEIA & 118 & 1{,}255.3 & $35.4\times$ & 27{,}878.4 & 54.0 & $22.1\times$ & $0.394\times$ & 32.2\% \\
E3-ClearScope & 41 & 103.5 & $1.7\times$ & 30{,}712.4 & 32{,}810.0 & $7.8\times$ & $2.750\times$ & 97.6\% \\
PA1 & 22 & 22.6 & $8.8\times$ & 2{,}454.4 & 333.5 & $366.6\times$ & $0.0119\times$ & 100.0\% \\
PA2 & 44 & 18.1 & $6.9\times$ & 141.8 & 114.0 & $20.8\times$ & $0.00064\times$ & 100.0\% \\
\bottomrule
\end{tabular}
\end{adjustbox}
\end{table}

\begin{figure}[!ht]
\centering
  \includegraphics[width=\textwidth]{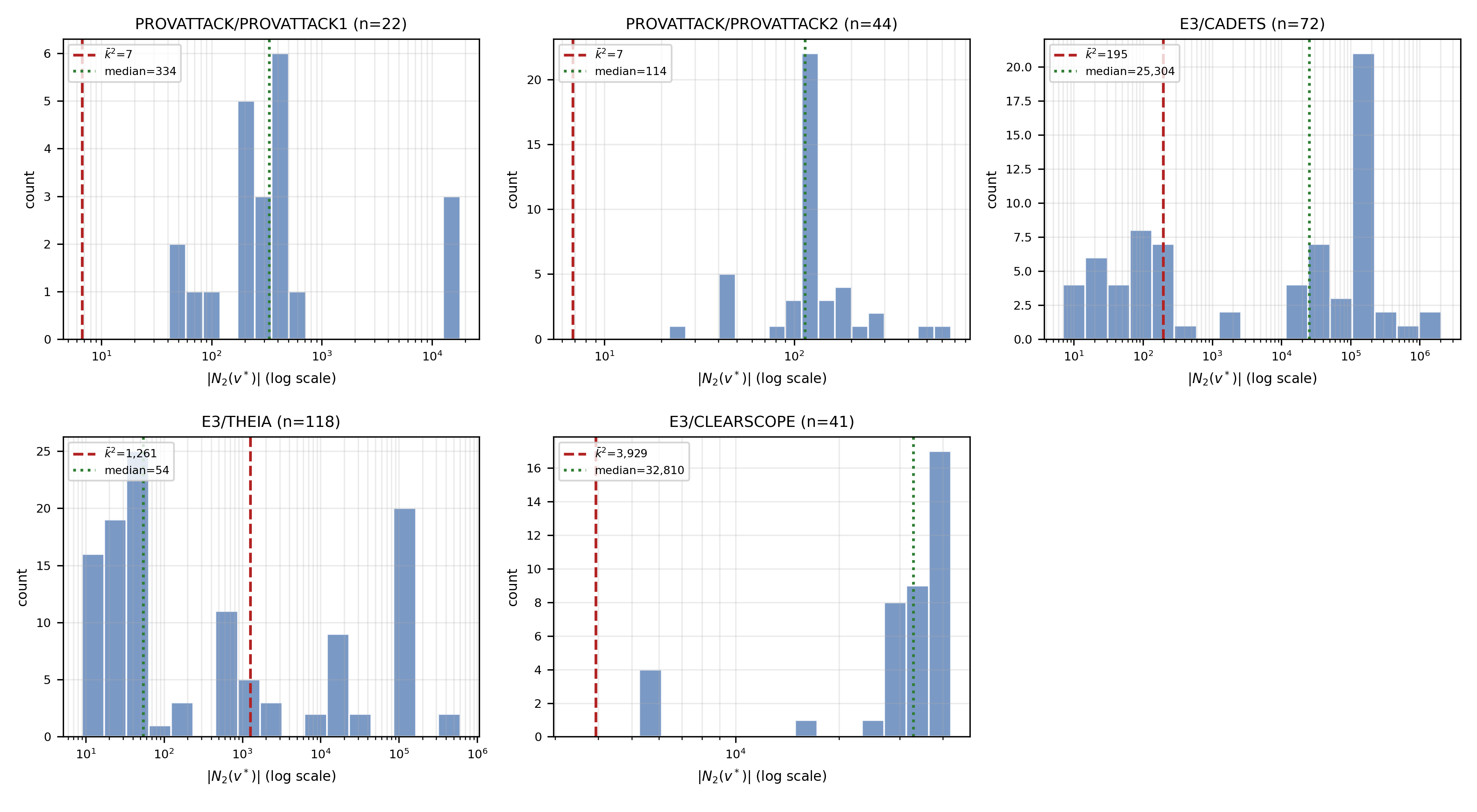}
\caption{Empirical distribution of $|\mathcal{N}_2(v^*)|$ for every ground-truth attack node $v^*$, by dataset (log-scale $x$-axis). The dashed line marks the raw-event-count reference scale $\bar{k}^2$ ($r=1$), not Proposition~2's actual ceiling $\bar{b}_2$ (Remark~(i)); the dotted line marks the empirical median. E3-Theia is markedly bimodal: a majority of attack nodes fall below this reference line, while a minority of high-degree outliers pull the mean two orders of magnitude above it.}
\label{fig:n2-distributions}
\end{figure}

All five configurations exceed the raw-event-count reference scale $\bar{k}^2$ on average, with mean$/\bar{k}^2$ ranging from $7.8\times$ on ClearScope to $682.7\times$ on CADETS. This is not a violation of Proposition~2 (Remark~(i)): $\bar{k}^2$ was never the theorem's ceiling, and the actual ceiling $\bar{b}_2$ is simply the mean $|\mathcal{N}_2|$ column itself, plus one. What this comparison shows instead is how misleading $\bar{k}^2$ is as a reference scale, for two compounding reasons. The ``deg.\ bias'' column gives the first: ground-truth attack nodes are not a representative sample of the graph's degree distribution. They sit at a systematically higher degree than the graph average, $612.6\times$ higher on CADETS, $35.4\times$ on THEIA, but only $1.7\times$ on ClearScope. The second is that $\bar{k}$ itself is the raw, non-deduplicated event count, not the simple-graph degree of Definition~1 (Table~\ref{tab:empirical-graphstats}). The mean$/\langle k^2\rangle$ column isolates the effect of fixing only this second issue, holding degree bias fixed. Against the correctly deduplicated second moment, CADETS, THEIA, PA1, and PA2 all fall \emph{below} 1 ($0.229\times$, $0.394\times$, $0.0119\times$, and $0.00064\times$ respectively): the measured two-hop balls are smaller than even a naive locally-tree-like estimate from $\langle k^2\rangle$ alone would predict, consistent with real provenance graphs having denser local clustering than a tree. Only E3-ClearScope still exceeds this reference scale, at $2.75\times$, a modest multiple next to the $7.8\times$ figure against raw $\bar{k}^2$. Remark~(iii) on Proposition~2 anticipates exactly this: $\langle k^2\rangle$, not $\bar{k}^2$, is the reference scale that should be compared to $\bar{b}_2$, and doing so resolves most of what looked like an extreme excess under the raw-event-count comparison.

The mean does not represent individual attack nodes well, though. The median and the ``\% $>\bar{k}^2$'' column (still measured against the raw-event-count reference scale, not against Proposition~2's actual ceiling) show three distinct patterns. On ClearScope and both PROVATTACK chains, exceeding $\bar{k}^2$ is near-universal (97.6\%--100\% of attack nodes individually exceed it), and the median tracks the mean closely. This is a bias shared broadly across the dataset. On CADETS, a majority (69.4\%) exceed $\bar{k}^2$, but the median ($25{,}303.5$) sits an order of magnitude below the mean ($132{,}834.6$). A smaller number of extreme hubs pull the average further up. THEIA shows the opposite pattern. Only 32.2\% of attack nodes exceed $\bar{k}^2$, and the median ($54.0$) sits \emph{below} it ($1{,}260.8$) by more than an order of magnitude. Figure~\ref{fig:n2-distributions} shows this as a clearly bimodal distribution. Most of THEIA's attack nodes sit well under the raw-event-count reference scale, and a small minority of hub-seated outliers drive the entire mean-level excess over it. Reporting only the mean, as Table~\ref{tab:empirical-n2} does for comparability with Proposition 2's expectation-form statement, hides this variation. The per-node data reveals it.

This first-party geometric measurement complements, rather than replaces, the detector-level inflation factors reported in Section~\ref{sec:protocols} ($\approx$95$\times$ for FLASH, confirmed across \citep{Jiang2025,Bilot2025b,Sun2025}). Those figures measure the P1/P2 precision ratio of a trained detector's actual predictions. Table~\ref{tab:empirical-n2} measures something different: the graph-geometric quantity $b_2(v^*)$ that Proposition~2's $\bar{b}_2$ averages. Its proof identifies this quantity as the mechanism behind the inflation, independent of any specific system.

The two measurements agree on one point: both exceed the raw-event-count reference scale $\bar{k}^2$ by a wide margin on most graphs, because real ground-truth attack nodes sit at a higher degree than an average node, giving a much larger 2-hop tolerance region than $\bar{k}^2$ alone would predict. Section~\ref{sec:detector-level} re-runs a trained detector under both P1 and P2 on these same five graphs, to measure this effect directly at the detector-output level, against the actual ceiling $\bar{b}_2$ rather than against the graph-geometric reference scale reported here.

\subsection{Detector-Level Empirical Validation}\label{sec:detector-level}

The measurements above are graph-geometric. No trained model is involved. This subsection closes that gap by re-running four detectors, THREATRACE \citep{Wang2022}, MAGIC, KAIROS \citep{Cheng2024}, and FLASH \citep{UrRehman2024}, under both P1 and P2 labeling, on the same five canonical graphs, across three random seeds per detector/dataset pair (20 configurations, up to 60 runs). Predictions were post-processed with a memory-efficient, sparse-matrix (CSR) reimplementation of the P1/P2 labeling procedure, checked bit-for-bit against an independently generated reference output before use (Data Availability statement). For each configuration, Table~\ref{tab:detector-level} reports four things: the number of seeds (out of three) with at least one P2 true positive (zero such seeds leaves $\text{IF}_{\text{empirical}}$ undefined, since precision$_{P2}=0$); mean P1 and P2 precision; the mean empirical inflation factor $\text{IF}_{\text{empirical}} = \text{precision}_{P1}/\text{precision}_{P2}$ over the seeds where it is defined; and that mean expressed as a fraction of the actual Proposition~2 ceiling $\bar{b}_2$ already reported for these five graphs in Table~\ref{tab:empirical-n2} (mean $|\mathcal{N}_2|+1$), which the bound $\text{IF}\leq\bar{b}_2/r$ guarantees this fraction cannot exceed (up to the $1/r$ recall factor, Remark~(i)).

\begin{table}[!ht]
\centering
\caption{First-Party Detector-Level Precision Inflation (P1 vs.\ P2), Four Systems, Five Canonical Graphs. ``$n$'' is the number of seeds (of 3) with at least one P2 true positive; mean IF and the IF/$\bar{b}_2$ ratio are computed only over those seeds. ``--'' marks configurations with zero such seeds (undefined IF). Mean prec.$_{P1}$ and mean prec.$_{P2}$ are averaged over all 3 seeds regardless of $n$, so for a row with $n<3$ these two means are not generally each other's numerator and denominator for mean IF$_{\text{emp.}}$, which is computed only over the $n$ qualifying seeds; the two conventions coincide only when $n=3$. $\bar{b}_2$ (dataset-level, from Table~\ref{tab:empirical-n2}: mean $|\mathcal{N}_2|+1$) is Proposition~2's actual ceiling; by the theorem, IF$_{\text{emp.}}$/$\bar{b}_2$ cannot exceed $1/r$ for the configuration's own recall $r$.}
\label{tab:detector-level}
\scriptsize
\setlength{\tabcolsep}{2.2pt}
\renewcommand{\arraystretch}{1.1}
\begin{adjustbox}{max width=\textwidth}
\begin{tabular}{@{}llrrrrrr@{}}
\toprule
\textbf{Dataset} & \textbf{System} & \textbf{$n$/3} & \textbf{mean prec.$_{P1}$} & \textbf{mean prec.$_{P2}$} & \textbf{mean IF$_{\text{emp.}}$} & \textbf{$\bar{b}_2$} & \textbf{IF$_{\text{emp.}}$/$\bar{b}_2$} \\
\midrule
E3-CADETS & THREATRACE & 3/3 & 0.7942 & 0.000241 & 3{,}288.6 & 132{,}835.6 & $0.025\times$ \\
E3-CADETS & MAGIC & 3/3 & 0.9306 & 0.000489 & 1{,}908.8 & 132{,}835.6 & $0.014\times$ \\
E3-CADETS & KAIROS & 1/3 & 0.4000 & 0.006061 & 46.0 & 132{,}835.6 & $0.0003\times$ \\
E3-CADETS & FLASH & 3/3 & 0.8016 & 0.000099 & 8{,}408.6 & 132{,}835.6 & $0.063\times$ \\
\addlinespace
E3-THEIA & THREATRACE & 3/3 & 0.4154 & 0.000168 & 2{,}467.4 & 27{,}879.4 & $0.089\times$ \\
E3-THEIA & MAGIC & 3/3 & 0.1861 & 0.000041 & 6{,}214.8 & 27{,}879.4 & $0.223\times$ \\
E3-THEIA & KAIROS & 3/3 & 0.7914 & 0.007538 & 105.3 & 27{,}879.4 & $0.004\times$ \\
E3-THEIA & FLASH & 3/3 & 0.7446 & 0.000642 & 2{,}460.0 & 27{,}879.4 & $0.088\times$ \\
\addlinespace
E3-ClearScope & THREATRACE & 3/3 & 0.2965 & 0.000368 & 805.5 & 30{,}713.4 & $0.026\times$ \\
E3-ClearScope & MAGIC & 3/3 & 0.4174 & 0.000633 & 665.3 & 30{,}713.4 & $0.022\times$ \\
E3-ClearScope & KAIROS & 3/3 & 0.7109 & 0.001227 & 650.7 & 30{,}713.4 & $0.021\times$ \\
E3-ClearScope & FLASH & 3/3 & 0.2968 & 0.000642 & 463.1 & 30{,}713.4 & $0.015\times$ \\
\addlinespace
PROVATTACK1 & THREATRACE & 3/3 & 0.1746 & 0.000227 & 770.4 & 2{,}455.4 & $0.314\times$ \\
PROVATTACK1 & MAGIC & 2/3 & 0.0044 & 0.000279 & 15.9 & 2{,}455.4 & $0.006\times$ \\
PROVATTACK1 & KAIROS & 0/3 & 0.0000 & 0.000000 & -- & 2{,}455.4 & -- \\
PROVATTACK1 & FLASH & 3/3 & 0.2709 & 0.000856 & 368.2 & 2{,}455.4 & $0.150\times$ \\
\addlinespace
PROVATTACK2 & THREATRACE & 3/3 & 0.0420 & 0.003322 & 12.6 & 142.8 & $0.088\times$ \\
PROVATTACK2 & MAGIC & 3/3 & 0.0389 & 0.003041 & 12.8 & 142.8 & $0.090\times$ \\
PROVATTACK2 & KAIROS & 1/3 & 0.3333 & 0.166667 & 2.0 & 142.8 & $0.014\times$ \\
PROVATTACK2 & FLASH & 2/3 & 0.4000 & 0.012099 & 8.5 & 142.8 & $0.060\times$ \\
\bottomrule
\end{tabular}
\end{adjustbox}
\end{table}

Three findings follow.

First, Proposition 2's central claim holds in direction across 19 of the 20 configurations with at least one P2 true positive: P1 systematically inflates measured precision relative to P2. (The twentieth, KAIROS on PROVATTACK1, detects nothing under P2 in any seed, so $\text{IF}_{\text{empirical}}$ is undefined.) Mean $\text{IF}_{\text{empirical}}$ ranges from $2.0\times$ (KAIROS, PROVATTACK2) to $8{,}408.6\times$ (FLASH, E3-CADETS). Every one of these 19 configurations also satisfies Proposition~2's actual bound with wide margin: the largest IF$_{\text{emp.}}$/$\bar{b}_2$ ratio observed is $0.314\times$ (THREATRACE, PROVATTACK1), well under the $1/r$ ceiling the theorem guarantees. The size of the effect is not uniform across systems, though. KAIROS's four non-zero configurations differ qualitatively from the other three systems' fifteen. The third finding below discusses this pattern.

This confirms, at first-party detector level and on graphs the present authors re-extracted themselves, the third-party inflation figures discussed in Section~\ref{sec:protocols}. It also refines them. The $\approx$95--100$\times$ figure attributed to FLASH by \citep{Jiang2025,Bilot2025b,Sun2025} sits, on these first-party reruns, closer to the low end of FLASH's own range ($8.5\times$ on PROVATTACK2 to $8{,}408.6\times$ on E3-CADETS) than to a single representative value. The inflation factor depends heavily on the dataset. A single figure quoted without its dataset is a property of that specific benchmark, not a constant of the method. This resolves an ambiguity in how the $\approx$95--100$\times$ anchor has been reported across sources.

Second, the dataset ranking by detector-level IF$_{\text{emp.}}$/$\bar{b}_2$ ratio does \emph{not} track the graph-geometric ranking of Table~\ref{tab:empirical-n2}'s mean$/\langle k^2\rangle$ column. Geometrically, E3-ClearScope has the largest ratio ($2.75\times$) and PROVATTACK2 the smallest ($0.00064\times$). At the detector level, PROVATTACK1 has the largest ratio (up to $0.314\times$, THREATRACE) and E3-ClearScope one of the smallest (up to $0.026\times$), nearly the reverse order. This is not a contradiction. The geometric ratio averages $b_2(v^*)$ over every ground-truth attack node in the graph. The detector-level ratio instead reflects the realized inflation only over the specific attack nodes a given detector actually flags under strict (P2) labeling, which is not a representative sample of the full attack-node population, any more than attack nodes are a representative sample of the whole graph (the ``deg.\ bias'' column, Table~\ref{tab:empirical-n2}). What both tables agree on, and what matters for Proposition~2 itself, is that every single configuration in both stays comfortably inside the theorem's bound; which dataset sits closest to that bound is a separate question this data does not settle, and the two notions of ``closest'' disagree.

Third, KAIROS behaves differently from the other three systems on most, but not all, datasets. Its IF$_{\text{emp.}}$/$\bar{b}_2$ ratio is the smallest of the four detectors on three of the four datasets where it detects anything at all (E3-CADETS: $0.0003\times$; E3-THEIA: $0.004\times$; PROVATTACK2: $0.014\times$), but on E3-ClearScope it is second-smallest ($0.021\times$), just above FLASH's $0.015\times$. The present data cannot fully explain the overall pattern. One plausible factor is KAIROS's low absolute recall in this pipeline (Section~\ref{sec:repro}). A detector that flags very few nodes has correspondingly few chances for the 2-hop neighbor-labeling mechanism behind Proposition 2 to turn false positives into P1 true positives, regardless of how degree-biased those nodes are. We report this as an open observation, not a settled explanation.

\section{Conclusion}\label{sec:conclusion}

The dominant evaluation convention in provenance-based intrusion detection is not a harmless simplification. Proposition 2 proves that the 2-hop TP criterion inflates precision by a factor that is always at least one and is bounded above by the mean size of a ground-truth attack node's two-hop neighborhood, divided by the detector's recall, with no assumption needed about how attack nodes or their neighbors are distributed in the graph. Four independent system/dataset combinations, spanning three years of published work, confirm that inflation happens empirically. The present authors validate the bound itself first-party too. This includes the graph-structural level (five graphs, Section~\ref{sec:empirical-validation}) and the detector-output level (four detectors re-run under both protocols on those same five graphs, 20 configurations, Section~\ref{sec:detector-level}), where every measured configuration stays comfortably inside the bound.

Two further field-wide failures make this inflation worse. Neither one offsets it. Zero of eight audited systems are independently reproducible. This paper's own detector reruns extend that finding. KAIROS fails outright (zero P2 true positives) in 55.6\% of runs. FLASH and MAGIC show seed-to-seed instability exceeding 100\% on the same host (Section~\ref{sec:repro}). And every evaluated system is evaded, every time, by structural mimicry attacks that leave the adversary's actual objective unchanged.

Three checks follow directly from these findings. None of them requires machine-learning expertise. First, ask which evaluation protocol (P1--P5, Table~\ref{tab:protocol-bias}) the vendor's reported precision assumes. Request the strict Protocol P2 figure on the same configuration. Treat a reported precision above 0.90 without this distinction as unverified. Second, request evidence of an adversarial evaluation against mimicry-style attacks (Requirement R4, Section~\ref{sec:adversarial}). Without such evidence, assume the system can be evaded by an adversary who disguises the surroundings of an intrusion rather than the intrusion itself. Third, treat single-run benchmark numbers as provisional. Request the mean and standard deviation across multiple seeds (Requirement R3). The seed-to-seed instability documented here exceeds 100\% for some detector/dataset pairs. A single favorable run is not evidence of typical performance. A vendor's existing documentation, or a short and specific benchmark request, can answer each of these three checks.

None of these three problems is impossible to fix on its own. The precision inflation factor is now formally characterized. Its size is predictable from graph structure alone. The reproducibility failures trace back to specific, named, fixable mechanisms (Table~\ref{tab:repro-failures}), not to diffuse negligence. The adversarial fragility follows the same pattern. No system has been evaluated against an adaptive adversary. This is a gap in what evaluations require, not in what defenses are possible. What is missing is institutional adoption, not technical capability. Venues that adopt RIGOR (Table~\ref{tab:compliance-checklist}) --- requiring Protocol P2 reporting alongside P1, mandatory artifact evaluation, and a standard mimicry baseline (Requirements R1--R4) --- would restore, at comparatively low technical cost, the correspondence between this field's headline numbers and what they actually support. Until that happens, a published F1 above 0.90 on DARPA TC under Protocol P1 is a claim about a labeling convention, not evidence of operational security.

\clearpage

\section*{CRediT authorship contribution statement}

\textbf{Oussama Benreskallah:} Conceptualization, Methodology, Software, Validation, Formal analysis, Investigation, Data curation, Writing -- original draft, Visualization. \textbf{Hamida Seba:} Conceptualization, Supervision, Validation, Writing -- review \& editing. \textbf{Walid-Khaled Hidouci:} Supervision. \textbf{Karima Amrouche:} Supervision.

\section*{Declaration of competing interest}

The authors declare that they have no known competing financial interests or personal relationships that could have appeared to influence the work reported in this paper.

\section*{Data availability}

This paper generates new first-party data: the graph-structural and detector-level measurement scripts and their aggregate outputs described in Section~\ref{sec:empirical-validation}, and the RIGOR evaluation-reporting checklist (Table~\ref{tab:compliance-checklist}). These are available at \url{https://github.com/obenreskallah/RIGOR}. No new raw provenance data were collected; all raw graphs analyzed are third-party benchmark releases, cited where first used. DARPA Transparent Computing benchmark data discussed in this paper are publicly available at \url{https://github.com/darpa-i2o/Transparent-Computing}.

\section*{Funding}

Funding: This research received no specific grant from any funding agency in the public, commercial, or not-for-profit sectors. No sponsor played any role in the design, execution, interpretation, or writing of this study.

\section*{Declaration of generative AI and AI-assisted technologies in the manuscript preparation process}

During the preparation of this work, the author(s) used an AI language model (Claude, Anthropic) to assist with checking and improving the style of the text and verifying mathematical formulas. After using this tool, the author(s) reviewed and edited the content as needed and take full responsibility for the content of this publication.

\bibliographystyle{elsarticle-num-names}
\bibliography{paperA_CompSec}

\end{document}